\documentclass[11pt,a4paper]{article}
\usepackage[T1]{fontenc}
\usepackage[utf8]{inputenc}
\usepackage{amsmath,amssymb,amsthm}
\usepackage{booktabs}
\usepackage[margin=2.6cm]{geometry}
\usepackage[colorlinks=true,allcolors=blue]{hyperref}
\newtheorem{theorem}{Theorem}
\newtheorem{proposition}[theorem]{Proposition}
\newtheorem{lemma}[theorem]{Lemma}
\newtheorem{corollary}[theorem]{Corollary}
\theoremstyle{remark}
\newtheorem{remark}[theorem]{Remark}

\newcommand{\R}{\mathbb{R}}
\newcommand{\sym}{\operatorname{sym}}
\newcommand{\conv}{\operatorname{conv}}
\newcommand{\cone}{\operatorname{cone}}
\newcommand{\CUT}{\mathrm{CUT}}
\newcommand{\Diag}{\operatorname{Diag}}
\newcommand{\diag}{\operatorname{diag}}
\newcommand{\bC}{\beta_C}
\newcommand{\bQ}{\beta_Q}
\newcommand{\one}{\mathbf{1}}

\title{Symmetrized noncontextuality polytopes for confusabilities:\\
facets for $n\le5$, liftings of cut-polytope facets,\\ and certified quantum bounds}
\author{Maurizio Falconi\\[3pt]\small Independent researcher, Parma, Italy\\
\small \texttt{maurizio.falconi47@gmail.com}}
\date{29 December 2026}

\begin{document}
\maketitle

\begin{abstract}
The symmetrized confusability polytope $\Pi_n$ is the set of symmetrized overlap data $(S_{ij}, D_i)$ compatible
with a preparation-noncontextual model of $n$ pairs of preparations with equal averages and $n$ binary measurements; its face
$D=\one$ is the cut polytope $\CUT_n$. We address Problem~30 of the OpenContexts list, which asks for the facets
of $\Pi_n$, for those that restrict to facets of $\CUT_n$, and for their quantum violations.
(i)~We prove that the facets of $\Pi_n$ through a facet of $\CUT_n$, apart from $D_i\le1$, correspond to the
vertices of an explicit polyhedron built from that facet, that they do not change with $n$, and we give them in
closed form for odd cliques: $(2k+1)!/2^k$ lifts, symmetrizations of relabeled forms of Gisin's inequalities $\mathrm{AS}_{2k}$.
An equivalent formula was announced, without an available proof, in a deposit that has since been removed; the
proof, the stability statement and the complete lists are given here.
(ii)~We give a short proof that zero-lifting preserves facets of $\Pi_n$, a theorem of S.~G.~Kim on symmetric
bilinear forms.
(iii)~By exact computation with a verifier independent of the generator, $\Pi_5$ has $1\,607\,322$ facets in
$463$ classes. Only two classes are lifts
of facets of $\CUT_5$; only two do not involve the diagonal $D$, one of them built on the
pentagon, whose analogues on the Paley graphs with $13$ and $17$ points are facets of $\Pi_{13}$ and
$\Pi_{17}$; $245$ classes are facets of the correlation polytope $\CUT(K_{5,5})$ and $218$ are not.
(iv)~For every facet of $\Pi_5$ other than $\pm D_i\le 1$ the critical visibility is either $1/\sqrt2$ (three
CHSH-type classes) or lies in $[8\sqrt5/25,\ \sqrt6/3]$, with both ends attained; so for $n\le5$ no facet is more
robust to noise than CHSH. This fails for $n\ge20$, by a known example of Fishburn and Reeds, and for qubits
when $n\ge24$, by a known example of Brierley, Navascu\'es and V\'ertesi; for large
$n$ the optimum tends to the inverse of a Grothendieck constant.
The facet lists, the enclosures and the closed forms are established in exact arithmetic.
\end{abstract}

\section{Introduction}

Two-state overlaps, or confusabilities, are among the simplest quantities that witness the failure of
noncontextual models \cite{SchmidSpekkens2018,GalvaoBrod2020,WagnerBarbosaGalvao2024}. Problem~30 of the
OpenContexts list \cite{OpenContexts,Problem30}, posed by R.~Wagner and E.~Zambrini Cruzeiro, isolates a family of
polytopes behind such inequalities. In the scenario $\mathcal S_n$ there are preparations
$P_i, P_i^\perp$ ($i=1,\dots,n$) such that the mixtures $\tfrac12(P_i+P_i^\perp)$ are operationally equivalent
for all $i$, and binary measurements $M_1,\dots,M_n$ with no imposed equivalence. With
\[
E_{ij}=p(0|P_i,M_j)-p(0|P_i^\perp,M_j),\qquad S_{ij}=\tfrac12(E_{ij}+E_{ji})\ (i<j),\qquad D_i=E_{ii},
\]
$\Pi_n\subset\R^{n(n+1)/2}$ is the image of the noncontextual polytope under $p\mapsto(S,D)$. The face
$D=\one$ is the cut polytope $\CUT_n$ in $\pm1$ coordinates \cite{DezaLaurent}. The problem asks for
(a)~the facets of $\Pi_n$; (b)~for each facet of $\CUT_n$, the facets of $\Pi_n$ that restrict to it and their
dependence on $D$; (c)~a classification of the remaining facets; (d)~the maximal quantum violation and the
critical visibility $v^*$ of each class under depolarization of the preparations, for qubits and without a
bound on the dimension.

The problem page records what was known: $\Pi_n$ is the projection onto party-symmetric correlators of the local
polytope with $n$ binary settings per party (via the map of \cite{WrightFarkas2023}), of the kind studied in
\cite{BancalGisinPironio2010}; it has $8$, $42$, $1112$ facets for $n=2,3,4$; the facets for $n=3$ are described,
and each triangle facet extends in three ways for $n=3,4$; for $n=4$ the CHSH inequalities on four-cycles appear
with no dependence on $D$ and most facets do not reduce to facets of the cut polytope; within the family of
qubit realizations whose measurements are aligned with the preparations the best visibility is $4/5$ for $n=3$
and, numerically, $1/\sqrt2$ for $n=4,5,6$; and the limit of that visibility for large $n$ is the inverse of
the Grothendieck constant of order three \cite{AcinGisinToner2006}.

\paragraph{Results.}
\begin{enumerate}
\item \emph{Lifting} (Section~\ref{sec:lifting}). For a facet $c\cdot S\ge c_0$ of $\CUT_n$ supported on
$m\le n$ indices, the facets of $\Pi_n$ that contain it are $D_i\le1$ and
$c\cdot S\ge c_0-\tfrac12\sum_i w_i(1-D_i)$ with $w$ a vertex of a polyhedron $W_f\subset\R^m$
(Theorem~\ref{thm:L}); the latter do not depend on $n$ (Theorem~\ref{thm:S}). For hypermetric facets the set function
$f$ has a closed form, and for the odd-clique inequalities the lifts are listed explicitly:
$(2k+1)!/2^k$ of them, that is $3$, $30$, $630$ (Corollary~\ref{cor:clique}).
\item \emph{Zero-lifting} (Theorem~\ref{thm:Z}): a facet of $\Pi_m$ is a facet of $\Pi_n$ for all $n\ge m$. In the
language of symmetric bilinear forms this is a theorem of Kim \cite{Kim2021}; we give a short proof.
\item \emph{Classification} (Section~\ref{sec:class}). Complete facet lists for $n\le4$ with $f$-vectors, and
for $n=5$: $463$ classes, $1\,607\,322$ facets (Theorem~\ref{thm:five}), with a description of the classes:
restriction to $\CUT_5$, dependence on $D$, relation to the correlation polytope $\CUT(K_{5,5})$ and to
symmetric Bell polytopes with marginals (Proposition~\ref{prop:B}). One of the two classes without $D$ is the
pentagon case of an inequality defined for every Paley graph, which is a facet also for $13$ and $17$ points
and is not for $9$, $25$ and $29$ (Section~\ref{sec:paley}).
\item \emph{Quantum bounds} (Section~\ref{sec:quantum}). Certified enclosures of $v^*$ for all classes with
$n\le5$ and for $36$ classes of lifts at $n=7$; exact values for the extremal classes at $n=5$
(Theorem~\ref{thm:values}); the limit $n\to\infty$ (Proposition~\ref{prop:G}).
\end{enumerate}
Problem~30 asks for all $n$. We answer~(b) for all $n$ in the form of Theorems~\ref{thm:S} and~\ref{thm:L},
and treat~(a), (c) and~(d) for $n\le5$, with the values of~(d) given as certified enclosures and, for the
extremal classes, in closed form. In the terms of the problem list \cite{Problem30} this is a partial result,
not a solution.

\paragraph{What is not new.}
Several ingredients are known.
The description of the noncontextual set as $\conv\{ab^T\}$ and of the quantum set by Tsirelson vectors
(Propositions~\ref{prop:P1} and~\ref{prop:P3}) is known \cite{Problem30,Tsirelson1987}, and
Proposition~\ref{prop:P3}(iii) is also in \cite{Christensen2026}; we include short direct proofs. A formula equivalent to Theorem~\ref{thm:L}, together with the slice structure of
Proposition~\ref{prop:P2}(ii), the dual formula for the quantum maximum (given as an equality, of which Lemma~\ref{lem:dual}
is the upper bound) and the statement that ``the vertical facets are
exactly $D_i\le1$ and $-D_i\le1$'', appears in the abstract of a deposit of 12 December 2026
\cite{HeZenodo}, which the repository removed on 18 December; its text is not available to us, so we cannot compare proofs. We
learned of the deposit on 20 December, from a list of works citing \cite{BancalGisinPironio2010}, after the
formula of Theorem~\ref{thm:L} had been obtained and tested by computer on 19 December; the record had been
removed before this work began. Theorem~\ref{thm:Z} is a theorem of Kim on symmetric bilinear forms
\cite{Kim2021} (Section~\ref{sec:lifting}), and the inequalities of Corollary~\ref{cor:clique} are symmetrizations of
relabeled forms of the inequalities $\mathrm{AS}_{2k}$ of \cite[Section~IV]{Gisin2009}. We did not find Theorem~\ref{thm:S} stated for $\Pi_n$, nor the closed form
of $f$ in Corollary~\ref{cor:hyp}, nor the fact that the list of Corollary~\ref{cor:clique} is complete.
That qubits attain the quantum maximum of every $5\times5$ correlation expression follows from a rank bound
for extreme correlation matrices that Tsirelson stated without proof \cite[Eq.~(2.23)]{Tsirelson1993} and that
is proved in \cite[Corollary~3.10]{GriblingDeLaatLaurent2017}; the bound proved in \cite{Tsirelson1987} is not
strict and allows rank four for $5+5$ settings, which qubits do not reach. That case is stated as open in
\cite{VertesiPal2009}, where a numerical search found no counterexample. Further items are known and
are attributed where they appear: the inequality \eqref{eq:pentagon}, as a correlation inequality
\cite{Gisin2009} and as an inequality for two-state overlaps \cite{WagnerBarbosaGalvao2024}; the quantum values of
classes $5$ and $6$ of Table~\ref{tab:four} and the bound $v^*\ge1/\sqrt2$ for $n\le4$ \cite{Li2020}, which a recent
preprint \cite{AbdulHadi2026}, by a computer-assisted proof, extends to all matrices with five columns; the principle of simultaneous lifting behind Theorems~\ref{thm:S} and~\ref{thm:L}; Lemma~\ref{lem:conf}, an instance of a bound of \cite{EppingKampermannBruss2013}; a
symmetric $20\times20$ matrix with $\bQ/\bC>\sqrt2$ \cite{FishburnReeds1994}; and a $24\times24$ matrix with
ratio above $\sqrt2$ for qubits \cite{BrierleyNavascuesVertesi2016}. All facets of the correlation polytopes $\CUT(K_{4,4})$ and $\CUT(K_{5,5})$
were enumerated in \cite{AvisImaiIto2006,DezaDutour2016}; since $\CUT(K_{n,n})$ is invariant under
the exchange of the parties, its projection $\Pi_n$ is also its section by the symmetric matrices, so every facet of
$\Pi_n$ is cut out by a facet of $\CUT(K_{n,n})$ with its coefficient matrix symmetrized, and the facets of $\Pi_4$ and
$\Pi_5$ can be derived from those lists. $245$ of our $463$ classes are themselves facets of $\CUT(K_{5,5})$
(Section~\ref{sec:corr}). The facet $D_1=1$ of $\Pi_5$ is the symmetric
Bell polytope of \cite{BancalGisinPironio2010} for four settings.

\paragraph{Related work.}
Triangular elimination \cite{AvisImaiItoSasaki2005,AvisImaiIto2008} turns a facet of $\CUT_n$ into a facet of
the cut polytope of $K_{1,m_A,m_B}$ by adding one setting for each eliminated edge, with marginals, and gives one inequality
rather than all facets through a face; Pironio's lifting \cite{Pironio2005} concerns full Bell polytopes. Neither
treats the symmetrized polytope with its diagonal coordinates. The dimension needed for correlation
expressions was studied in \cite{VertesiPal2009}. In the optimal form $u_i=(p_i,q_i)$, $v_i=(p_i,-q_i)$ of
Proposition~\ref{prop:P3}(iii) the vectors of one party are the mirror images of those of the other. Qubit
strategies in which the measurement directions of one party are the mirror images of those of the other in a
plane of the Bloch sphere are studied in \cite{HsuEtAl2026} for Bell inequalities that are symmetric under the
exchange of the parties, among them a correlation expression with nine settings per party; this is a property
of the measurements, while that of Proposition~\ref{prop:P3}(iii) is a property of the vectors $u_i$, $v_i$,
and the two are related through the state. Every non-trivial facet of the correlation polytope has a quantum violation
\cite{EscolaCalsamigliaWinter2020}; this applies to the facets of $\Pi_n$ that are facets of $C_n$, not to all
of them. For three settings, the projection onto the off-diagonal moments alone is treated in
\cite{GazdzickiGiacosaPiesowicz2026}. Our search was a phrase search in the full texts of $36$ arXiv papers, of
which only a few were read in full, the lists of works citing four of them, and keyword queries on arXiv and Zenodo;
further queries, with other terms, were made between 21 and 25 December 2026. ``Not found'' in this paper means not found within
these limits.

\paragraph{Status of the claims.}
Statements labelled Theorem, Proposition, Lemma or Corollary in Sections~\ref{sec:setting}
and~\ref{sec:lifting}, Propositions~\ref{prop:B} and~\ref{prop:G} and Lemma~\ref{lem:conf} have proofs given in
the text; Lemma~\ref{lem:conf} is a special case of a known bound \cite{EppingKampermannBruss2013}. Theorems~\ref{thm:four}, \ref{thm:five} and~\ref{thm:values} and Proposition~\ref{prop:paley} are
computer-assisted: they rest on exact integer or algebraic computations performed by programs that are separate
from those that produced the data. The descriptive counts of Sections~\ref{sec:restr}--\ref{sec:vertical} are
exact computations, made by one program each and recomputed with independent
code (Section~\ref{sec:verification}). Nothing in this paper is a floating-point claim unless it says so.

\section{Setting}\label{sec:setting}

Throughout, $n\ge2$ and $[n]=\{1,\dots,n\}$. For a real $n\times n$ matrix $E$,
$\sym(E)=\big((E_{ij}+E_{ji})/2\big)_{i<j},(E_{ii})_i$. For $a\in\{\pm1\}^A$ and coefficients $c$ on the pairs of
$A$, $c_A(a)=\sum_{i<j\in A}c_{ij}a_ia_j$. $\CUT_n=\conv\{(a_ia_j)_{i<j}: a\in\{\pm1\}^n\}$.

\subsection{The noncontextual set}

A noncontextual model of $\mathcal S_n$ consists of a measurable space $\Lambda$, probability measures
$\mu_i,\mu_i^\perp$ with $\mu_i+\mu_i^\perp=2\nu$ for all $i$ (preparation noncontextuality for the stated
equivalences) and response functions $\xi_j:\Lambda\to[0,1]$ for outcome $0$ of $M_j$, with
$p(0|P,M_j)=\int\xi_j\,d\mu_P$.

\begin{proposition}\label{prop:P1}
The set of matrices $E$ arising from noncontextual models is $C_n:=\conv\{ab^T: a,b\in\{\pm1\}^n\}$. Hence
$\Pi_n=\sym(C_n)=\conv\{\sym(ab^T)\}$.
\end{proposition}
\begin{proof}
Since $\mu_i\le2\nu$, $\mu_i$ has a density $1+\alpha_i$ with respect to $\nu$ with $\alpha_i\in[-1,1]$, and
$\mu_i^\perp$ has density $1-\alpha_i$. With $\beta_j=2\xi_j-1$,
$E_{ij}=2\int\alpha_i\xi_j\,d\nu=\int\alpha_i\beta_j\,d\nu$, because $\int\alpha_i\,d\nu=0$. For each
$\lambda$ the matrix $\alpha(\lambda)\beta(\lambda)^T$ lies in $C_n$, which is compact and convex. Conversely,
for $ab^T$ take $\Lambda=\{+,-\}$, $\nu$ uniform, $\alpha_i(\lambda)=\lambda a_i$,
$\xi_j(\lambda)=(1+\lambda b_j)/2$; mixtures of models are models.
\end{proof}

$C_n$ is the correlation polytope of the bipartite scenario with $n$ binary settings per party, that is, the
cut polytope of the complete bipartite graph $K_{n,n}$ in $\pm1$ coordinates.

\subsection{Vertices, slices and symmetries}

For $a,b\in\{\pm1\}^n$ let $s=a\circ b$ (entrywise product). Then $\sym(ab^T)$ has $D=s$ and
$S_{ij}=a_ia_js_i$ if $s_i=s_j$, $S_{ij}=0$ otherwise. As a symmetric matrix,
$\tfrac12(ab^T+ba^T)=xx^T-yy^T$ with $x$ the restriction of $a$ to $\{s=+1\}$ and $y$ its restriction to
$\{s=-1\}$. We write $v(a,s)$ for this point.

\begin{proposition}\label{prop:P2}
(i) The points $v(a,s)$ are the vertices of $\Pi_n$; there are $4^{n-1}+2^{n-1}$ of them.
(ii) For $s\in\{\pm1\}^n$ and $Z=\{s=-1\}$, the face $\{D=s\}$ of $\Pi_n$ is
$\CUT_{[n]\setminus Z}\times(-\CUT_Z)$ with zero mixed coordinates. In particular $\{D=\one\}=\CUT_n$.
(iii) $\dim\Pi_n=n(n+1)/2$.
\end{proposition}
\begin{proof}
$D=s$ is a vertex of the cube, so $\{D=s\}$ is a face; on it $S_{ij}=a_ia_j$ for $i,j\notin Z$,
$-a_ia_j$ for $i,j\in Z$ and $0$ otherwise, which gives (ii), and the points are products of vertices, hence
extreme. The point depends on $a|_{[n]\setminus Z}$ and on $a|_Z$ up to a sign each:
$2\cdot2^{n-1}+(2^n-2)2^{n-2}=4^{n-1}+2^{n-1}$. For (iii): $\CUT_n$ has dimension $n(n-1)/2$, and the points
$D=\one$, $D=\one-2e_i$ ($i\in[n]$) are affinely independent in the $D$ coordinates.
\end{proof}

The numbers of vertices are $6$, $20$, $72$, $272$, $1056$, $4160$ for $n=2,\dots,7$.

\emph{Symmetries.} $\Pi_n$ is invariant under relabelings $i\mapsto\pi(i)$, under the sign flips
$S_{ij}\mapsto\varepsilon_i\varepsilon_jS_{ij}$ with $D$ fixed (exchange of $P_i$ and $P_i^\perp$ together with
the outcomes of $M_i$), and under the central inversion $(S,D)\mapsto-(S,D)$ (exchange of the outcomes of all
measurements). These generate a group of order $n!\,2^{n-1}\cdot2$ ($3840$ for $n=5$); \emph{classes} of facets
are its orbits.

\subsection{The quantum set and the visibility}

A quantum realization consists of states $\rho_i,\rho_i^\perp$ on a finite-dimensional Hilbert space with
$\tfrac12(\rho_i+\rho_i^\perp)=\bar\rho$ for all $i$, and effects $0\le M_j\le1$. With
$\Delta_i=\tfrac12(\rho_i-\rho_i^\perp)$ and $B_j=2M_j-1$, $E_{ij}=\operatorname{Tr}[\Delta_iB_j]$.

\begin{proposition}\label{prop:P3}
(i) The set of quantum $E$ is $T_n=\{(u_i\cdot v_j)_{ij}: u_i,v_j \text{ real vectors of norm}\le1\}$.
(ii) For qubits it is the same set with $u_i,v_j\in\R^3$.
(iii) $\sym(T_n)=\{G_P-G_Q: G_P,G_Q\succeq0,\ \diag(G_P+G_Q)\le\one\}$, read on the upper triangle and the
diagonal.
\end{proposition}
\begin{proof}
(i) $\Delta_i$ is supported on the support of $\bar\rho$; with
$A_i=\bar\rho^{-1/2}\Delta_i\bar\rho^{-1/2}$ one has $-1\le A_i\le1$ there, and
$E_{ij}=\operatorname{Tr}[(A_i\bar\rho^{1/2})^\dagger(\bar\rho^{1/2}B_j)]$ is a Hilbert--Schmidt inner
product of two operators of norm at most one; it is real, so it is the inner product of the corresponding
vectors in the underlying real space. Conversely, Tsirelson's construction \cite{Tsirelson1987} with
anticommuting Hermitian unitaries $\gamma_k$ on $\mathbb C^N$, $A_i=\sum_ku_{ik}\gamma_k$,
$B_j=\sum_kv_{jk}\gamma_k$, $\bar\rho=1/N$, $\rho_i=(1+A_i)/N$, $\rho_i^\perp=(1-A_i)/N$ realizes
$u_i\cdot v_j$.
(ii) For a qubit, $\Delta_i=a_i\cdot\sigma/2$ and $B_j=b_0+m_j\cdot\sigma$ with $|b_0|+|m_j|\le1$, so
$E_{ij}=a_i\cdot m_j$, and $|a_i|\le1$ because $\bar\rho\pm\Delta_i\ge0$; conversely $\bar\rho=1/2$, $b_0=0$.
(iii) With $p_i=(u_i+v_i)/2$, $q_i=(u_i-v_i)/2$:
$\tfrac12(u_i\cdot v_j+u_j\cdot v_i)=p_i\cdot p_j-q_i\cdot q_j$ and
$|p_i|^2+|q_i|^2=\tfrac12(|u_i|^2+|v_i|^2)\le1$. Conversely realize $G_P$ and $G_Q$ in orthogonal subspaces
and put $u_i=p_i+q_i$, $v_i=p_i-q_i$.
\end{proof}

We write a linear functional as $\langle W,E\rangle=\sum_{i,j}W_{ij}E_{ij}$ with $W$ a symmetric matrix, so that
$\langle W,E\rangle=\sum_{i<j}2W_{ij}S_{ij}+\sum_iW_{ii}D_i$; $\bC(W)$ and $\bQ(W)$ are its maxima over $\Pi_n$
and over $T_n$. Depolarizing the preparations with visibility $v$ scales $E$ by $v$, so the critical visibility
of a facet $\langle W,E\rangle\le\bC$ is $v^*=\bC/\bQ$.

\begin{lemma}[dual bound]\label{lem:dual}
If $t\in\R^n_{\ge0}$ and $\Diag(t)\pm W\succeq0$, then $\bQ(W)\le\sum_it_i$.
\end{lemma}
\begin{proof}
The block matrix $\begin{pmatrix}\Diag(t)&-W\\-W&\Diag(t)\end{pmatrix}$ is positive semidefinite (conjugate
by $(x\pm y)/\sqrt2$), hence $\sum_it_i(|u_i|^2+|v_i|^2)-2\sum_{ij}W_{ij}u_i\cdot v_j\ge0$.
\end{proof}

This is weak duality for the semidefinite program of \cite{Wehner2006}. For symmetric matrices
\cite[Corollary~4.2]{Christensen2026} has the same bound, with equality for a suitable $t$ (there $\bQ$ appears as the
norm dual to the Schur multiplier norm), and Proposition~\ref{prop:P3}(iii) is Corollary~2.3 there.

\begin{remark}[dimension]\label{rem:D}
By Proposition~\ref{prop:P3}(iii) and the rank bound for extreme points of spectrahedra
\cite{Pataki1998,Barvinok1995}, $\bQ(W)$ is attained with $p_i\in\R^{r_P}$, $q_i\in\R^{r_Q}$ and
$r_P(r_P+1)/2+r_Q(r_Q+1)/2\le n$. For $n\le7$ the largest $r_P+r_Q$ allowed here equals the largest rank allowed by Tsirelson's bound
$r(r+1)/2<m_A+m_B$ for arbitrary matrices \cite[Eq.~(2.23)]{Tsirelson1993} (stated there without proof and
proved in \cite[Corollary~3.10]{GriblingDeLaatLaurent2017}), which already gives $r\le3$ for
$n=5$; the symmetric bound is smaller by one only at $n=8,11,15,19$ (for $n\le20$). For $n\le5$ the first
bound alone gives $r_P+r_Q\le3$, so the consequence below does not depend on Tsirelson's bound. We use only this
consequence: \emph{for $n\le5$ the qubit value of every facet equals its value without dimension bound.}
\end{remark}

\section{Liftings}\label{sec:lifting}

\subsection{Zero-lifting}

\begin{theorem}[zero-lifting]\label{thm:Z}
Let $m\ge2$ and let $h\ge0$ define a facet of $\Pi_m$. Read with zero coefficients on the new coordinates, it
defines a facet of $\Pi_n$ for every $n\ge m$.
\end{theorem}
\begin{proof}
It suffices to pass from $m$ to $m+1$. The inequality is valid for $\Pi_{m+1}$, since it does not involve the
new coordinates and the restriction of a vertex of $\Pi_{m+1}$ to the old ones is a vertex of $\Pi_m$. A root
$r=v(a,s)$ of the facet extends to four vertices of $\Pi_{m+1}$ (three if $s$ is constant) by
the choice of $a_{m+1},s_{m+1}\in\{\pm1\}$, and for the same reason all of them are roots. Let $x_+(r)$ and $x_-(r)$ be the
restrictions of $a$ to $\{s=+1\}$ and to $\{s=-1\}$, as vectors of $\R^m$. The new coordinates
$\big((S_{i,m+1})_{i\le m},D_{m+1}\big)$ of the extension are $(a_{m+1}x_+(r),+1)$ if $s_{m+1}=+1$ and
$(-a_{m+1}x_-(r),-1)$ if $s_{m+1}=-1$. Differences of extensions of the same root give the directions
$(0;x_+(r);0)$, $(0;x_-(r);0)$ and $(0;x_+(r)+x_-(r);2)$.
The vectors $x_\pm(r)$, $r$ a root, span $\R^m$: otherwise they lie in a subspace $U$ of dimension at most
$m-1$ and all roots $xx^T-yy^T$ lie in the space of symmetric matrices supported on $U$, of dimension at most
$m(m-1)/2$, whereas the roots of a facet span an affine space of dimension $m(m+1)/2-1>m(m-1)/2$
(Proposition~\ref{prop:P2}(iii)). Hence the direction space of the affine hull of the extended roots contains
$\{0\}\times\R^{m+1}$ and projects onto the direction space of the old roots; its dimension is at least
$(m+1)(m+2)/2-1$.
\end{proof}

The coefficient matrices $W$ of the facets of $\Pi_n$, normalized to $\bC(W)=1$, are the extreme points of the unit
ball of the symmetric bilinear forms $x^TWy$ on the real space $\ell_\infty^n$, whose norm is $\bC(W)$. In that language
Theorem~\ref{thm:Z} is \cite[Theorem~1]{Kim2021}, and the lists for $n=2$ and $n=3$ are \cite[Theorem~2]{Kim2009} and \cite[Theorem~4]{Kim2022} (see also \cite{Kim2017}).
Zero-lifts of inequivalent facets are inequivalent, so the number of classes is non-decreasing in $n$.

\subsection{Facets through a facet of the cut polytope}

Let $m\le n$, let $c$ be supported on the pairs of $[m]$, and assume that \emph{$c\cdot S\ge c_0$ defines a
facet of $\CUT_n$}. For $m\ge3$ this holds as soon as it defines a facet of $\CUT_m$ (zero-lifting for cut
polytopes \cite{DezaLaurent}); for $m=2<n$ it fails ($S_{12}\ge-1$ is an edge of $\CUT_3$, and $11$ facets of
$\Pi_3$ pass through it). Let
\[
G=\{x\in\Pi_n: D=\one,\ c\cdot S=c_0\},\qquad \pi(S,D)=(\tau,\delta)=(c\cdot S-c_0,\ \one-D)\in\R\times\R^n .
\]
The facets of $\Pi_n$ that contain $G$ are the facets $D_i\le1$, which contain the whole face $D=\one$, and
those that restrict to $G$ on it: the object of part~(b) of the problem.

\begin{lemma}\label{lem:aff}
The affine hull of $G$ is $\pi^{-1}(0)$.
\end{lemma}
\begin{proof}
$G\subset\pi^{-1}(0)$ and both have dimension $n(n-1)/2-1$, since $G$ is a facet of $\CUT_n$.
\end{proof}

\begin{lemma}\label{lem:cone}
Let $K=\cone\{\pi(v): v \text{ a vertex of }\Pi_n\}$. A linear functional $\ell$ on $\R^{1+n}$ gives a valid
inequality $\ell(\pi(x))\ge0$ for $\Pi_n$ if and only if $\ell\ge0$ on $K$; it defines a facet of $\Pi_n$
containing $G$ if and only if it defines a facet of $K$; and every facet of $\Pi_n$ containing $G$ arises in
this way.
\end{lemma}
\begin{proof}
For $g$ in the relative interior of $G$, the cone generated by $\Pi_n-g$ contains the linear space of $G-g$,
which is the kernel of the linear part of $\pi$ by Lemma~\ref{lem:aff}; so it is the preimage of $K$, and its
faces correspond to the faces of $\Pi_n$ that contain $G$.
\end{proof}

\begin{lemma}\label{lem:gen}
For $v=v(a,s)$ let $Z=\{i\le m: s_i=-1\}$ and $Y=\{i>m: s_i=-1\}$. Then
$\tau(v)=c_{[m]\setminus Z}(a)-c_Z(a)-c_0$ and $\delta(v)=2(\one_Z,\one_Y)$.
\end{lemma}
\begin{proof}
By the coordinates of $v(a,s)$ given before Proposition~\ref{prop:P2}, since $c$ is supported on the pairs of
$[m]$.
\end{proof}

\begin{theorem}[stability]\label{thm:S}
$K=K_m\times\R_{\ge0}^{n-m}$, where $K_m$ is the cone of the case $n=m$. Hence the facets of $\Pi_n$ that
contain $G$ are the facets of $\Pi_m$ that contain it, with the same inequalities, together with $D_i\le1$ for
$i>m$.
\end{theorem}
\begin{proof}
The case $n=m$ satisfies the hypothesis: the coordinate projection maps the roots of $c\cdot S\ge c_0$ in
$\CUT_n$ onto its roots in $\CUT_m$, so an affine relation on the latter that is not a multiple of
$c\cdot S=c_0$ would also hold on the former.
By Lemma~\ref{lem:gen} the generators are $(\tau_Z(a),2\one_Z,2\one_Y)$ with $Y$ arbitrary and $\tau_Z(a)$
independent of $Y$. With $Z=\emptyset$ and $a$ a root of the cut facet one gets $(0,0,2\one_Y)$; every
generator is the sum of $(\tau_Z(a),2\one_Z,0)$ and $(0,0,2\one_Y)$.
\end{proof}

For $Z\subseteq[m]$ define
\[
f(Z)=c_0+\max_a c_Z(a)-\min_a c_{[m]\setminus Z}(a),\qquad f(\emptyset)=0,
\]
and $W_f=\{w\in\R^m: w(Z)\ge f(Z)\text{ for all non-empty }Z\subseteq[m]\}$, where $w(Z)=\sum_{i\in Z}w_i$.

\begin{theorem}[lifting]\label{thm:L}
The facets of $\Pi_n$ that contain $G$ are $D_i\le1$ ($i\in[n]$) and
\[
c\cdot S\ \ge\ c_0-\frac12\sum_{i\le m}w_i\,(1-D_i),\qquad w \text{ a vertex of } W_f .
\]
\end{theorem}
\begin{proof}
By Theorem~\ref{thm:S} take $n=m$. By Lemma~\ref{lem:gen}, $\min_a\tau_Z(a)=-f(Z)$. For $Z=\emptyset$ there is
a non-root $a$, with $\tau>0$, so $e_0=(1,0)\in K_m$ and
$K_m=\cone\big(\{e_0\}\cup\{(-f(Z),2\one_Z): Z\ne\emptyset\}\big)$. Its dual cone is
$\{(\theta,\omega):\theta\ge0,\ 2\omega(Z)\ge\theta f(Z)\ \forall Z\}$; for $\theta=1$ this is
$\{w=2\omega\in W_f\}$ and for $\theta=0$ it is $\omega\ge0$. $W_f$ is non-empty with recession cone
$\R^m_{\ge0}$, hence pointed, and the extreme rays of the dual cone are $(1,w/2)$ with $w$ a vertex of $W_f$,
and $(0,e_i)$. $K_m$ is full-dimensional and pointed, so its facets are $\delta_i\ge0$ and
$\tau+\tfrac12w\cdot\delta\ge0$. Apply Lemma~\ref{lem:cone}.
\end{proof}

The dependence on $D$ is therefore linear, with weights given by the vertices of a polyhedron determined by two
numbers per subset $Z$: the largest value of the form inside $Z$ and the smallest outside. As noted in the
Introduction, an equivalent formula is announced in \cite{HeZenodo}. The principle is classical: it is that of
simultaneous lifting in $0$--$1$ programming, where the lifted facets correspond to the extreme points of a polyhedron
defined by a set function (see the survey \cite{HojnyEtAl2020}, which credits the general case to Peled and Zemel, and, for
the epigraph of a set function, \cite[Proposition~3]{AtamturkNarayanan2022}; for the Boolean quadric polytope, which is
linearly equivalent to a cut polytope, see \cite{SheraliLeeAdams1995}). It applies to $\Pi_n$ with $(1-D_i)/2$ as lifted variables, since in the
coordinates $D_i$ and $S_{ij}+\tfrac12(D_i-D_j)$, $i<j$, every vertex of $\Pi_n$ has entries $\pm1$; an index outside
$[m]$ adds only the constraint $w_i\ge0$, which is Theorem~\ref{thm:S}. What is specific to $\Pi_n$ is the form of $f$.

\begin{corollary}[greedy rule]\label{cor:greedy}
If $f$ is supermodular, the vertices of $W_f$ are the marginal vectors
$w^\sigma_{\sigma(k)}=f(\{\sigma(1),\dots,\sigma(k)\})-f(\{\sigma(1),\dots,\sigma(k-1)\})$, $\sigma$ a permutation
of $[m]$ \cite{Edmonds1970,Shapley1971}.
\end{corollary}
\begin{proof}
By supermodularity $w^\sigma\in W_f$, and it satisfies with equality the $m$ independent constraints of the sets
$Z_k=\{\sigma(1),\dots,\sigma(k)\}$, so it is a vertex. A linear functional bounded below on $W_f$ has coefficients
$\omega\ge0$; choose $\sigma$ with $\omega_{\sigma(1)}\ge\dots\ge\omega_{\sigma(m)}$ and put $\omega_{\sigma(m+1)}=0$. Then
$\omega\cdot w=\sum_k(\omega_{\sigma(k)}-\omega_{\sigma(k+1)})\,w(Z_k)\ge\omega\cdot w^\sigma$ for $w\in W_f$, so the
minimum is attained at $w^\sigma$ and there are no other vertices.
\end{proof}

\begin{corollary}[hypermetric facets]\label{cor:hyp}
Let $c_{ij}=b_ib_j$, $c_0=(1-\sum_ib_i^2)/2$ with $b\in\mathbb Z^m_{\ge0}$ of odd sum, and assume the inequality
is facet-defining. Then
\[
f(Z)=\tfrac12\big(1+b(Z)^2-\gamma([m]\setminus Z)^2\big)-\sum_{i\in Z}b_i^2,\qquad
\gamma(A)=\min_{\varepsilon\in\{\pm1\}^A}\Big|\sum_{i\in A}\varepsilon_ib_i\Big| ,
\]
and $f$ is supermodular, so Corollary~\ref{cor:greedy} gives all the lifts.
\end{corollary}
\begin{proof}
The formula follows from $c_A(a)=\tfrac12\big((\sum_{i\in A}b_ia_i)^2-\sum_{i\in A}b_i^2\big)$; for $Z=\emptyset$ it gives
$f(\emptyset)=0$, since $\gamma([m])=1$ for a facet. Let $Z\subset[m]$, $i\ne j$ in $[m]\setminus Z$,
$A=[m]\setminus(Z\cup\{i,j\})$, $x=\gamma(A\cup\{i\})$ and $y=\gamma(A\cup\{j\})$. By the formula,
$f(Z\cup\{i,j\})+f(Z)\ge f(Z\cup\{i\})+f(Z\cup\{j\})$ reads $\gamma(A)^2+\gamma(A\cup\{i,j\})^2\le x^2+y^2+2b_ib_j$.
If $y+b_j\le x+b_i$, then $\gamma(A)\le y+b_j$ and $\gamma(A\cup\{i,j\})\le|x-b_j|$, so the left side is at most
$x^2+y^2+2b_j(y+b_j-x)\le x^2+y^2+2b_ib_j$. The other case is symmetric.
\end{proof}

\begin{corollary}[odd cliques]\label{cor:clique}
For $\sum_{i<j\le2k+1}S_{ij}\ge-k$: $f$ depends on $j=|Z|$ only, $f=j(j-2)/2$ for $j$ even and $(j-1)^2/2$ for
$j$ odd; it is supermodular; and the lifts are
\[
\sum_{i<j}S_{ij}\ \ge\ -k-\sum_i\lambda_i\,(1-D_i),\qquad
\lambda \text{ a rearrangement of } (0,0,1,1,\dots,k-1,k-1,k),
\]
$(2k+1)!/2^k$ in number: $3$ for the triangle ($S_{12}+S_{13}+S_{23}\ge D_l-2$), $30$ for the pentagonal
inequality, $630$ for the heptagonal one.
\end{corollary}
\begin{proof}
The inequality defines a facet \cite{DezaLaurent}. In Corollary~\ref{cor:hyp} take $b=(1,\dots,1)$: $\gamma(A)$ is $0$ or
$1$ according to the parity of $|A|$, which gives the two formulas. The increments $f(j)-f(j-1)$, $j=1,\dots,2k+1$, are
$0,0,2,2,\dots,2k-2,2k-2,2k$; they do not decrease, so $f$ is supermodular, and by Corollary~\ref{cor:greedy} the vertices
of $W_f$ are the $(2k+1)!/2^k$ rearrangements of this sequence, $w=2\lambda$.
\end{proof}
Before the symmetrization these inequalities are known. For $\lambda=(0,1,\dots,k-1,k,k-1,\dots,1,0)$ the lift reads
$\langle M,E\rangle\le k(k+1)$ for symmetric $E$, with $M_{ii}=\lambda_i$, $M_{ij}=-1$ for $i<j$ and $M_{ij}=0$ for $i>j$, and the
other lifts are its permutations. Without its last row and its first column, which are zero, $M$ is, up to the order of the
columns and a change of all signs, the matrix of the inequality $\mathrm{AS}_{2k}\le k(k+1)$ of Gisin
\cite[Section~IV]{Gisin2009}, given there with numerical evidence that it is tight. $\mathrm{AS}_2$ is the CHSH inequality, and
$\mathrm{AS}_4$, whose matrix is symmetric, is also class $5$ of Table~\ref{tab:four}.

\paragraph{Checks.} Theorems~\ref{thm:S} and~\ref{thm:L} were compared with an enumeration that never forms
$f$ (facets of the tangent cone, exact arithmetic) for six hypermetric classes up to $n=7$: $b=(1^3)$,
$(1^5)$, $(2,1^5)$, $(1^7)$, $(2,2,1^5)$, $(3,1^6)$, with $3$, $30$, $220$, $630$, $1760$, $975$ lifts. Other
programs repeated the comparison for each of the $56$ facets of $\CUT_5$ and of the $368$ facets of $\CUT_6$, which up to
symmetry are the first three of these classes, and for the clique-web facet below. The number $630$ was computed from
Corollary~\ref{cor:clique} before the enumeration at $n=7$ was run. For hypermetric facets $f$ is always
supermodular (Corollary~\ref{cor:hyp}; sign flips reduce the general case to $b\ge0$). This does not hold for all facets: for a
clique-web facet of $\CUT_7$ ($c_{ij}=b_ib_j-[ij\in\mathcal C]$ with $\mathcal C$ the five-cycle $12345$, $b=(1,1,1,1,1,-1,-1)$, $c_0=-4$)
Theorem~\ref{thm:L} gives $200$ lifts while the greedy rule would give $255$ vectors.

\section{Classification for \texorpdfstring{$n\le5$}{n <= 5}}\label{sec:class}

\subsection{\texorpdfstring{$n\le4$}{n <= 4}}

\begin{theorem}[computer-assisted]\label{thm:four}
$\Pi_2$, $\Pi_3$, $\Pi_4$ have $8$, $42$, $1112$ facets in $2$, $3$, $8$ classes. Their $f$-vectors
$(f_0,\dots,f_{\dim-1})$ are
\begin{align*}
n=2:&\quad (6,\ 12,\ 8),\\
n=3:&\quad (20,\ 126,\ 344,\ 424,\ 228,\ 42),\\
n=4:&\quad (72,\ 1784,\ 16262,\ 70616,\ 163876,\ 215184,\ 161362,\ 66484,\ 13608,\ 1112).
\end{align*}
\end{theorem}

The facet counts are those of the problem page. The classes of $\Pi_4$ are represented by
\begin{align*}
\text{class }1\quad& D_1\le1,\\
\text{class }2\quad& S_{12}+\tfrac12(D_1-D_2)\le1 \quad\text{(CHSH)},\\
\text{class }3\quad& S_{12}+S_{13}+S_{24}-S_{34}\le2 \quad\text{(four-cycle)},\\
\text{class }4\quad& -S_{12}-S_{13}-S_{23}+D_3\le2 \quad\text{(relaxed triangle)},\\
\text{class }5\quad& S_{12}+S_{13}+S_{14}+S_{23}-S_{34}+\tfrac12(D_1-2D_2+D_3)\le3,\\
\text{class }6\quad& 2S_{12}+2S_{13}+S_{14}+S_{23}+S_{24}-2S_{34}+\tfrac12(D_1-2D_2-D_3+2D_4)\le5,\\
\text{class }7\quad& 3S_{12}+2S_{13}+S_{14}+2S_{23}+S_{24}-2S_{34}-D_2-D_3+D_4\le6,\\
\text{class }8\quad& 2(S_{12}+S_{13}+S_{14})+S_{23}+S_{24}+S_{34}+D_1-D_2-D_3-2D_4\le6 .
\end{align*}
Classes $1$ and $2$ are the classes of $\Pi_2$, class $4$ appears at $n=3$, and classes $3$, $5$, $6$, $7$,
$8$ at $n=4$; all persist for larger $n$ by Theorem~\ref{thm:Z}. Classes $1$ to $4$ are described on the problem
page; class $4$ is also, in the same coordinates, \cite[Eq.~(13)]{RodriguesLackey2017}, where Appendix~E lists the
$105$ facets of the face $D_4=1$ of $\Pi_4$. Up to the symmetries of $C_4$, classes $5$ and $6$ are the two inequalities of
\cite[Eqs.~(4) and~(5)]{Gisin2009}, where the critical visibility of the first is given numerically as $0.7348$.
Table~\ref{tab:four} gives their data.

\begin{table}[ht]
\centering\small
\begin{tabular}{@{}rrll@{}}
\toprule
class & orbit & $v^*$ & facet of $C_4$\\
\midrule
1 & 8 & no violation & yes\\
2 & 24 & $1/\sqrt2$ & yes\\
3 & 24 & $1/\sqrt2$ & no\\
4 & 96 & $1/\sqrt2$ & no\\
5 & 192 & $3\sqrt6/10$ & yes\\
6 & 192 & $5/(2\sqrt{10+\sqrt2})$ & yes\\
7 & 384 & $[0.73800195,\,0.73800196]$ & no\\
8 & 192 & $68/91$ & no\\
\bottomrule
\end{tabular}
\caption{Facet classes of $\Pi_4$. Class 4 consists of the lifts of the triangle facets of $\CUT_4$ and of
their images under the central inversion. The interval is a certified enclosure. The values of classes 5 and 6 are proven
in \cite{Li2020}; for class 5 and class 8 see also Section~\ref{sec:quantum}. The four classes that are facets of the correlation
polytope $C_4=\CUT(K_{4,4})$ are the four classes of \cite{AvisImaiIto2006}.}
\label{tab:four}
\end{table}

\subsection{\texorpdfstring{$n=5$}{n = 5}}

$\Pi_5$ has dimension $15$ and $272$ vertices.

\begin{theorem}[computer-assisted]\label{thm:five}
$\Pi_5$ has $1\,607\,322$ facets, in $463$ classes: the eight zero-lifted classes of $\Pi_4$ and $455$ classes
that involve all five indices.
\end{theorem}

The orbit sizes are $3840$ ($384$ classes), $1920$ ($64$), $960$ ($9$), and $640$, $240$, $192$, $120$, $40$,
$10$ (one each). $54$ classes are simplicial. The two largest facets have $136$ vertices: $D_1\le1$
($27\,412$ ridges) and the CHSH facet ($85\,585$ ridges). The list of representatives with the invariants
discussed below is provided as an ancillary file. How the theorem is proved is described in
Section~\ref{sec:verification}.

\subsection{Restriction to the cut polytope: parts (b) and (c)}\label{sec:restr}

The face $D=\one$ is a copy of $\CUT_5$, with $40$ triangle facets and $16$ pentagonal facets. Besides
$D_i\le1$, exactly two classes contain a facet of it: the lifts of the triangle facets ($120$ facets, three
through each triangle facet; with their images under the central inversion, a class of $240$) and the lifts
of the pentagonal facets ($480$ facets, thirty through each pentagonal facet; a class of $960$). These are the numbers of Corollary~\ref{cor:clique}, obtained here from the complete list
without using it. The other $460$ classes ($1\,606\,112$ facets) meet $\CUT_5$ in a face of dimension at most
$7$ (largest dimension over the class equal to $1,\dots,7$ for $39$, $180$, $176$, $39$, $13$, $8$, $5$ classes).
So at $n=5$ almost all facets are ``remaining facets'' in the sense of part~(c).

\subsection{Dependence on \texorpdfstring{$D$}{D}}

The numbers of classes with $0,1,\dots,5$ non-zero coefficients on $D$ are $2$, $2$, $12$, $39$, $166$, $242$.
Exactly two classes do not involve $D$: the four-cycle inequality (class 3 above, noted on the problem page),
and one class that appears at $n=5$ ($192$ facets, $30$ vertices per facet). After a sign flip it reads
\begin{equation}\label{eq:pentagon}
\sum_{ij\in\mathcal C}S_{ij}-\sum_{ij\notin\mathcal C}S_{ij}\ \le\ 4,
\end{equation}
where $\mathcal C$ is a five-cycle on the indices: the pentagon minus the pentagram. Its coefficient matrix is, up to
sign, the Seidel matrix of the pentagon; it satisfies $W^2=5I-J$ with $J$ the all-ones matrix. As an
inequality for two-state overlaps it is known: written for $r_{ij}=(1+S_{ij})/2$ it has the same form, with bound $2$ in
place of $4$, and is one of the facets listed for five states in \cite[Appendix~C, Table~I]{WagnerBarbosaGalvao2024},
where five qubit states reach $5\sqrt5/4$; as a facet of the clique partitioning polytope of $K_n$, $n\ge5$, it is the
$2$-chorded cycle inequality of \cite[Theorem~5.1]{GrotschelWakabayashi1990} for a cycle of length five (for $K_5$ see
also \cite[Eq.~(20)]{DezaGrotschelLaurent1991}). It is known as a correlation inequality too: it is
equivalent, under the symmetries of the correlation polytope $\CUT(K_{5,5})$, to the inequality $D5_1$ of Gisin \cite{Gisin2009}
(Section~\ref{sec:corr}).

\subsection{Relation to the correlation polytope}\label{sec:corr}

\begin{remark}\label{rem:corr}
If $W$ is symmetric and $\langle W,E\rangle\le\beta$ defines a facet of $C_n$, then it defines a facet of
$\Pi_n$: the face $F$ has dimension $n^2-1$, the kernel of $\sym$ has dimension $n(n-1)/2$, so
$\dim\sym(F)\ge n(n+1)/2-1$, and $\sym(F)$ is the proper face of $\Pi_n$ cut out by the same inequality.
This is the argument of \cite[Section~2.1]{BancalGisinPironio2010}.
\end{remark}

The converse fails for every $n\ge3$, as Kim showed \cite{Kim2020}. An example is the relaxed triangle inequality, class $4$
of Theorem~\ref{thm:four}: it is the mean of the CHSH inequality $-E_{12}-E_{13}-E_{32}+E_{33}\le2$ and its transpose, so it does
not define a facet of $C_n$. (The converse is stated in \cite[Theorem~3.6(a)]{Kim2023} for a class of norms that includes that of
$\ell_\infty^n$, $n\ge3$, for which it therefore does not hold.) By exact rank of the tight vertices $ab^T$: \emph{$245$ of the $463$ classes
($853\,682$ facets) are facets of $C_5$, and $218$ classes ($753\,640$ facets) are not}; the faces of $C_5$ they
define have dimension $23$ ($197$ classes), $22$ ($18$) or $21$ ($3$). By Remark~\ref{rem:corr} and
Theorem~\ref{thm:five}, the facets of $C_5$ with a symmetric coefficient matrix are exactly these $853\,682$.
Under the symmetry group of $C_5$ generated by signed permutations of the rows, signed permutations of the
columns and transposition, the $245$ classes form $229$ orbits (sixteen orbits contain two classes of $\Pi_5$
each), which contain $1\,548\,918\,610$ facets of $C_5$.

Deza and Dutour Sikiri\'c \cite{DezaDutour2016} enumerated the facets of $\CUT(K_{5,5})$:
$16\,482\,678\,610$ facets in $1282$ orbits. Hence \emph{$229$ of the $1282$ orbits contain an inequality with
a symmetric coefficient matrix}, about $9.4\%$ of the facets. For $n=4$ the same computation gives $4$ orbits
with $27\,968$ facets in all, in agreement with the four classes of \cite{AvisImaiIto2006} and with the
numbers of \cite{DezaDutour2016}: every facet orbit of $C_4$
has a symmetric representative. We compared our $229$ orbits with the list of orbit representatives distributed by Dutour Sikiri\'c for
\cite{DezaDutour2016} (file \texttt{CUT\_Knm/DataK55} of
\url{https://github.com/MathieuDutSik/Polyhedral_Cut_polytopes}, as of 22 December 2026): each of them is one
of the $1282$ orbits, with the same number of facets, and none of the other $1053$ orbits contains an
inequality with a symmetric coefficient matrix. The same orbits are counted in
\cite[Appendix~C, Table~I]{FaleiroEtAl2026}, where the list is not printed and its
completeness is only conjectured: $1281$ besides the trivial one, of which $154$ are called
party-permutation invariant. The criterion is not stated there; we find a symmetric member in $228$ of them, and in $154$
the member that is largest in lexicographic order, read row by row, is symmetric.

With coefficients in $\{0,\pm1\}$ there are three such orbits: $D_1\le1$, CHSH, and one orbit on all five
indices, which contains \eqref{eq:pentagon} and a second class of $\Pi_5$,
$S_{12}+S_{13}+S_{14}+S_{15}+S_{23}-S_{25}-S_{34}+S_{45}+\tfrac12(D_2-D_3+D_4-D_5)\le4$. This agrees with a
count attributed to Gisin in \cite{AvisImaiIto2006} (exactly one facet correlation inequality with coefficients
$0,\pm1$ involving exactly $(5,5)$ settings). The inequality is not printed there. One with these properties
is printed in \cite[Appendix~A, Eq.~(8)]{Gisin2009} under the name $D5_1$: its coefficient matrix has first
row $(1,1,0,1,1)$, each further row is the previous one shifted to the left, the entry that falls out
re-entering on the right with the opposite sign, and the bound is $8$. This matrix is symmetric and, by our
computation, lies in the orbit above. So \eqref{eq:pentagon} is a symmetric form of a known correlation
inequality.

\subsection{Vertical facets and symmetric Bell polytopes}\label{sec:vertical}

\begin{proposition}\label{prop:B}
The facet $D_n=1$ of $\Pi_n$ is the party-symmetric local polytope with marginals for $n-1$ binary settings per
party, in the coordinates $2S_{in}=A_i+B_i$, $2S_{ij}=A_iB_j+A_jB_i$, $D_i=A_iB_i$ ($i,j<n$).
\end{proposition}
\begin{proof}
A vertex with $D_n=1$ is $\sym(ab^T)$ with $a_n=b_n$, and $(a,b)$, $(-a,-b)$ give the same point, so
$a_n=b_n=1$; then $2S_{in}=a_i+b_i$ and the other coordinates are the symmetrized correlators of the
deterministic strategy $(a,b)$ restricted to $[n-1]$. Every deterministic strategy arises.
\end{proof}

So every facet of that symmetric Bell polytope is a ridge of $\Pi_n$, and rotating $D_n\le1$ around it gives a
facet of $\Pi_n$. For $n=5$ the facet $D_1=1$ has $136$ vertices and $27\,412$ facets. They form $100$ classes under the $384$
symmetries of $\Pi_5$ that fix the facet, and $90$ classes when two facets are identified whenever a
relabeling of settings and outcomes of the full scenario $(2,4,2)$ maps one to the other; $55$ of the $90$
are facets of the full local polytope. The numbers $136$, $90$ and $55$ are those of Bancal, Gisin and
Pironio \cite{BancalGisinPironio2010}. In $\Pi_5$, $87$ classes ($252\,570$ facets) share a ridge with some facet
$\pm D_i\le1$ and $376$ classes ($1\,354\,752$ facets) share none. Of the $245$ classes that are facets of
$C_5$, $59$ are adjacent to a facet $\pm D_i\le 1$; of the $218$ that are not, $28$ are.

\section{Quantum bounds}\label{sec:quantum}

\subsection{Values for \texorpdfstring{$n\le5$}{n <= 5}}

\begin{theorem}[computer-assisted]\label{thm:values}
Let $F$ be a facet of $\Pi_n$, $n\le5$, other than $\pm D_i\le1$ (which has no quantum violation).
\begin{enumerate}
\item $v^*(F)\ge1/\sqrt2$, with equality exactly for the three CHSH-type classes (classes $2$, $3$, $4$ of
Section~\ref{sec:class} and their zero-liftings).
\item For $n=5$ and $F$ not of CHSH type, $8\sqrt5/25\le v^*(F)\le\sqrt6/3$. The lower end
($\approx0.71554$) is attained exactly by the two classes of Section~\ref{sec:corr} with coefficients in
$\{0,\pm1\}$ on five indices; the upper end ($\approx0.81650$) exactly by one class.
\item The values are the same for qubits and without a bound on the dimension.
\end{enumerate}
\end{theorem}

For $n\le4$ the bound $v^*\ge1/\sqrt2$ follows from \cite{Li2020}, where the largest ratio $\bQ/\bC$ of $4\times4$
matrices is shown to be $\sqrt2$; for $5\times5$ matrices the same was known from numerical work (see the introduction of
\cite{Li2020}), and a preprint of 16 December 2026 \cite{AbdulHadi2026}, not refereed and not checked by us, gives a
computer-assisted proof for all real matrices with five columns and describes those that reach $\sqrt2$. Table~\ref{tab:exact} gives six classes of $\Pi_5$ for which we certify exact values, besides the three
CHSH-type classes; the value of class C is also in \cite{Li2020}, and that of class A is reached by the five qubit
states of \cite{WagnerBarbosaGalvao2024}. For each of the six the
proof is a pair of exact certificates in $\mathbb Q(\sqrt d)$: $t$ as in Lemma~\ref{lem:dual}, and $G_P$, $G_Q$
as in Proposition~\ref{prop:P3}(iii) with $\langle W,G_P-G_Q\rangle=\sum_it_i$. For all other classes the
theorem uses rational enclosures of width below $10^{-7}$, obtained from a rational dual vector $t$ and rational
vectors in $\R^3$; those of the $456$ classes not in the theorem's exceptional cases lie in
$[0.718228,\ 0.811049]$. Item~3 is Remark~\ref{rem:D}.

\begin{table}[ht]
\centering\small
\begin{tabular}{@{}lllll@{}}
\toprule
class & inequality & $\bC$ & $\bQ$ & $v^*$\\
\midrule
A & \eqref{eq:pentagon} & $4$ & $5\sqrt5/2$ & $8\sqrt5/25$\\
B & its partner in the same orbit of $C_5$ & $4$ & $5\sqrt5/2$ & $8\sqrt5/25$\\
C & class 5 of Table~\ref{tab:four} & $3$ & $5\sqrt6/3$ & $3\sqrt6/10$\\
D & class 8 of Table~\ref{tab:four} & $6$ & $273/34$ & $68/91$\\
E & lifts of the pentagonal facet, $-\sum_{i<j}S_{ij}+D_3+D_4+2D_5\le6$ & $6$ & $273/34$ & $68/91$\\
F & inequality \eqref{eq:classF} below & $8$ & $4\sqrt6$ & $\sqrt6/3$\\
\bottomrule
\end{tabular}
\caption{Exact quantum values at $n=5$.}
\label{tab:exact}
\end{table}

The class with the largest critical visibility is
\begin{equation}\label{eq:classF}
2(S_{12}+S_{13}+S_{14}+S_{15})+S_{23}+S_{24}+S_{34}-S_{35}-S_{45}-2D_2-\tfrac12(D_3+D_4)+2D_5\ \le\ 8 .
\end{equation}

\paragraph{The pentagon inequality by hand.} Write \eqref{eq:pentagon} as $\langle W,E\rangle\le8$ with
$W_{ij}=\pm1$ off the diagonal. Then $W\one=0$ and $W^2=5I-J$, and Lemma~\ref{lem:conf} below gives
$\bQ=5\sqrt5$, hence $v^*=8/(5\sqrt5)$.

\paragraph{CHSH-type classes.} Classes $2$, $3$, $4$ of Table~\ref{tab:four} are sums of one or two CHSH
expressions, so $\bQ\le\sqrt2\,\bC$, with equality for the planar vectors $u_i=(\cos\alpha_i,\sin\alpha_i)$,
$v_i=(\cos\beta_i,\sin\beta_i)$ with, in degrees, $\alpha=(0,90)$, $\beta=(45,-45)$ for class $2$;
$\alpha=\beta=(0,45,-45,90)$ for class $3$; $\alpha=(-90,-90,0)$, $\beta=(135,135,45)$ for class $4$. In particular the relaxed
triangle has $v^*=1/\sqrt2$ over all quantum realizations, against $4/5$ in the aligned family quoted on the
problem page.

\subsection{An inequality from Paley graphs}\label{sec:paley}

For a graph $\Gamma$ on $[n]$ let $W_\Gamma$ be $+1$ on the edges, $-1$ on the non-edges and $0$ on the
diagonal, and consider
\begin{equation}\label{eq:paley}
\sum_{ij\in\Gamma}S_{ij}-\sum_{ij\notin\Gamma}S_{ij}\ \le\ \tfrac12\,\bC(W_\Gamma).
\end{equation}
Inequality \eqref{eq:pentagon} is the case of the pentagon, which is the Paley graph on five points.

\begin{lemma}\label{lem:conf}
Let $W$ be symmetric with zero diagonal, $W\one=0$ and $W^2=nI-J$, as for every conference graph. Then
$\bQ(W)=n\sqrt n$.
\end{lemma}
\begin{proof}
The eigenvalues of $W$ are $0$ and $\pm\sqrt n$, so $\sqrt n\,I\pm W\succeq0$ and $\bQ\le n\sqrt n$ by
Lemma~\ref{lem:dual}. The matrices $P_\pm=\tfrac12(I-J/n\pm W/\sqrt n)$ are the spectral projections of $W$
on $\pm\sqrt n$. With $G_P=\tfrac n{n-1}P_+$ and $G_Q=\tfrac n{n-1}P_-$,
$\diag(G_P+G_Q)=\tfrac n{n-1}(1-\tfrac1n)\one=\one$ and
$\langle W,G_P-G_Q\rangle=\tfrac n{n-1}\operatorname{Tr}(W^2)/\sqrt n=n\sqrt n$; apply
Proposition~\ref{prop:P3}(iii).
\end{proof}

Lemma~\ref{lem:conf} is an instance of a known bound. For a real $M_1\times M_2$ coefficient matrix $g$,
Epping, Kampermann and Bru\ss\ \cite{EppingKampermannBruss2013} prove that the quantum value is at most
$\sqrt{M_1M_2}\,\|g\|_2$, where $\|g\|_2$ is the largest singular value (their Theorem~1), and that the bound
is attained when the rows of the matrices of left and of right singular vectors for that singular value all
have the same norm (their Corollary~1). Here $\|W\|_2=\sqrt n$, and the projection on the corresponding
singular space is $I-J/n$ on both sides, with constant diagonal; this gives $n\sqrt n$. We keep the proof
above because it is short and in the notation of Proposition~\ref{prop:P3}.

\begin{proposition}[computer-assisted]\label{prop:paley}
For the Paley graph on $n$ points, \eqref{eq:paley} defines a facet of $\Pi_n$ for $n=5$, $13$ and $17$, with
$\bC(W_\Gamma)=8$, $40$ and $64$. It does not define a facet for $n=9$, where $\bC(W_\Gamma)=24$.
\end{proposition}

The classical bounds are obtained by enumeration of all pairs $(a,b)$, and the facet property from the rank
over the rationals of the tight vertices ($30$, $1404$ and $374$ of them, of affine rank $14$, $90$ and $152$;
for $n=9$, $48$ tight vertices of affine rank $43$ instead of $44$). By Lemma~\ref{lem:conf} the critical
visibilities without a bound on the dimension are $8/(5\sqrt5)\approx0.7155$, $40/(13\sqrt{13})\approx0.8534$
and $64/(17\sqrt{17})\approx0.9131$; the realization in the proof of the lemma has dimension $n-1$, and the choice $G_P=\tfrac{2n}{n-1}P_+$,
$G_Q=0$, which is feasible because $W$ has zero diagonal, has dimension $(n-1)/2$. For $n=5,13,17$, with
the points labelled by the residues modulo $n$, the vectors $u_i=v_i=(\cos\tfrac{2\pi i}n,\sin\tfrac{2\pi i}n)$ also reach the maximum $n\sqrt n$, by the value of the quadratic
Gauss sum, so these values hold for qubits. So \eqref{eq:paley} gives facets of $\Pi_{13}$ and $\Pi_{17}$, polytopes of
dimension $91$ and $153$ whose complete facet lists are out of reach, but these are less robust to noise than the
pentagon. For $n=25$ and $n=29$ a computation, repeated by an independent program, gives
$\bC=120$ and $148$ and an exact second linear relation satisfied by all tight vertices, so \eqref{eq:paley}
is not a facet there; in particular the facet property does not hold for every prime $n\equiv1 \pmod 4$.

\subsection{Lifts of hypermetric facets up to \texorpdfstring{$n=7$}{n = 7}}

\begin{table}[ht]
\centering\small
\begin{tabular}{@{}llll@{}}
\toprule
cut facet, $b$ & lifts & classes & certified $v^*$\\
\midrule
$(1,1,1)$ & 3 & 1 & $1/\sqrt2$\\
$(1^5)$ & 30 & 1 & $68/91$\\
$(2,1^5)$ & 220 & 6 & $0.747568$ to $0.781480$\\
$(1^7)$ & 630 & 1 & $664/861$\\
$(2,2,1^5)$ & 1760 & 20 & $0.766726$ to $0.788617$\\
$(3,1^6)$ & 975 & 7 & $0.734615$ to $0.789338$\\
\bottomrule
\end{tabular}
\caption{Lifts of hypermetric facets (Theorem~\ref{thm:L}); classes under the permutations preserving $b$;
every value is certified by an enclosure of $v^*$ of width at most $1.1\times10^{-7}$.}
\label{tab:lifts}
\end{table}

Among the lifted hypermetric facets tested, only the triangle lifts reach the CHSH value
(Table~\ref{tab:lifts}). In every class vectors in $\R^3$ reach the certified upper bound within the width of
the enclosure, so these lifts show no gap between qubits and higher dimension. Correlation expressions whose maximum needs four
dimensions are known for $4\times7$ settings and, from numerical work, for $5\times6$
\cite[Section~III]{VertesiPal2009}. Some facets of $\Pi_6$ have the same property: for the facet
$S_{12}-S_{13}-S_{15}+S_{16}-S_{24}+S_{25}+S_{26}+S_{35}+S_{46}+2S_{56}+\tfrac12(D_6-D_5)\le5$ of $\Pi_6$ one has
$\bQ=(45-4\sqrt5)\sqrt{10+2\sqrt5}/20\approx6.8582$, with the dual vector
$t=\tfrac1{40}\sqrt{10+2\sqrt5}\,(15-\sqrt5,\,15-\sqrt5,\,5,\,5,\,25-3\sqrt5,\,25-3\sqrt5)$ in Lemma~\ref{lem:dual}, and an
exact computation (program in the package) shows that the vectors $u_i$, $v_j$ of every optimal realization span a space
of dimension four, so qubits do not reach this value; the best value found numerically in $\R^3$ is $6.8496$. The value of the heptagonal lifts is $664/861$, already for qubits. Indeed, for $\lambda=(0,0,1,1,2,2,3)$ the lift of
Corollary~\ref{cor:clique} is $\langle W,E\rangle\le12$ with $W=\Diag(\lambda+\tfrac12\one)-\tfrac12J$, and the other
lifts are its permutations. Let $\eta=(\kappa,\kappa,3,3,5,5,7)$ with $\kappa=210/83$, so that
$\sum_i1/\eta_i=2$. For $t_i=\eta_i-\lambda_i-\tfrac12$ the matrices
$\Diag(t)-W=\Diag(\eta-2\lambda-\one)+\tfrac12J$ and $\Diag(t)+W=\Diag(\eta)-\tfrac12J$ are positive semidefinite, so
$\bQ(W)\le\sum_it_i=\tfrac{2583}{166}$ by Lemma~\ref{lem:dual}. Equality holds, in the notation of
Proposition~\ref{prop:P3}(iii), for $q_i=\kappa/\eta_i\in\R$ and vectors $p_i\in\R^2$ with $|p_i|^2=1-q_i^2$ and
$\sum_ip_i=0$. Such vectors exist: $p_1=p_2=0$, and the largest of the other five lengths, $|p_7|$, is less than the sum
of the remaining four.

\subsection{Large \texorpdfstring{$n$}{n}}

Let $K_{\sym}(n)=\max_W\bQ(W)/\bC(W)$ over symmetric $n\times n$ matrices and let $K(p,q)$ be the same ratio
over all real $p\times q$ matrices.

\begin{proposition}\label{prop:G}
(i) The minimum of $v^*$ over the facets of $\Pi_n$ is $1/K_{\sym}(n)$.
(ii) $K(\lfloor n/2\rfloor,\lceil n/2\rceil)\le K_{\sym}(n)\le K(n,n)$.
(iii) The same holds with the quantum set restricted to qubits.
\end{proposition}
\begin{proof}
(i) $\Pi_n$ is full-dimensional and centrally symmetric, so every facet $F$ reads $\langle N_F,x\rangle\le1$
and the gauge of $\Pi_n$ is $\max_F\langle N_F,x\rangle$; if $\bC(W)=1$ then $\langle W,x\rangle$ is at most the
gauge, so $\bQ(W)\le\max_F\bQ(N_F)$. (ii) The upper bound is clear. For a $p\times q$ matrix $M$ take
$W=\begin{pmatrix}0&M\\M^T&0\end{pmatrix}$; then $a^TWb=a_1^TMb_2+b_1^TMa_2$, so $\bC(W)=2\bC(M)$ and likewise
$\bQ(W)=2\bQ(M)$. (iii) The same with vectors in $\R^3$.
\end{proof}

This is a remark assembled from standard ingredients (the block matrix appears, for a different quantity, in
\cite{FriedlandLim2020}), and the problem page already notes the limit $1/K_G(3)$ for the aligned qubit family.
Its content for Problem~30 is that part~(d) has, in the limit, the same answer over all facets of $\Pi_n$ as
for correlation Bell inequalities \cite{AcinGisinToner2006}: $\min v^*\to1/K_G$, and $1/K_G(3)$ for qubits,
with $1.43670\le K_G(3)\le1.455$ in the published literature \cite{DesignolleVertesiPokutta2024,DesignolleEtAl2023};
preprints of 2026 give $K_G(3)\ge1.438746$ \cite{MartonEtAl2026} and $K_G(3)<1.44705$ \cite{PortoDesignolleQuintino2026}, the
latter quoting also closer bounds, $1.44434<K_G(3)<1.44522$, from a research note. The
bound $1.43670$ is obtained in \cite{DesignolleVertesiPokutta2024} on a $97\times97$ matrix of \cite{DesignolleEtAl2023},
whose local bound we take from there (for an approximation with smaller integers it was computed exactly, by another
algorithm, in \cite{MartonEtAl2026}). The matrix is symmetric (we checked this on the file distributed
with the arXiv version of \cite{DesignolleVertesiPokutta2024}), so some facet of $\Pi_n$ has $v^*\le1/1.43670$
for qubits when $n\ge97$. By
Theorems~\ref{thm:four}, \ref{thm:five} and~\ref{thm:values}, $K_{\sym}(n)=\sqrt2$ for $2\le n\le5$. Without a bound on the dimension, $K_{\sym}(n)>\sqrt2$ already for $n=20$. Let $F$ be the $20\times5$ matrix
whose rows are the vectors $e_i\pm e_j$, $i<j$, of $\R^5$, and let $W=FF^T-\tfrac43I$, a symmetric matrix due
to Fishburn and Reeds \cite{FishburnReeds1994}. Then $\bC(W)=280/3$ and $\bQ(W)=400/3$, the latter attained
by vectors in $\R^5$, so $\bQ/\bC=10/7$ (see \cite{EppingKampermannBruss2013,DesignolleVertesiPokutta2024};
we recomputed both values). Since $K_{\sym}(n)$ is non-decreasing in $n$ (add a zero row and column), some
facet of $\Pi_n$ has $v^*\le7/10<1/\sqrt2$ for every $n\ge20$. For qubits, Brierley, Navascu\'es and V\'ertesi
\cite[Section~5.2]{BrierleyNavascuesVertesi2016} prove that $24$ settings per party are enough to go below the
visibility $1/\sqrt2$ of CHSH for the two-qubit Werner state. The supplementary notebook in the arXiv source of their paper gives a
$24\times24$ integer matrix $M$, with local bound $228\,504$, and a single list of $24$ unit vectors
$p_i\in\R^3$ for the two parties. The matrix $M$ is not symmetric, and we take $W=M+M^T$. We recomputed
$\bC(M)=228\,504$ and $\bC(W)=457\,008$ by enumeration of the sign vectors, and checked in exact arithmetic
that $\langle W,G\rangle>\sqrt2\,\bC(W)$ for the Gram matrix $G$ of rational vectors of norm at most one close
to the $p_i$. So $\bQ(W)/\bC(W)>\sqrt2$ already with vectors in $\R^3$ and, by Proposition~\ref{prop:G} and the
same monotonicity, some facet of $\Pi_n$ has $v^*<1/\sqrt2$ for qubits for every $n\ge24$. The first $n$ with $K_{\sym}(n)>\sqrt2$
therefore lies between $6$ and $20$, and the first one for qubits between $6$ and $24$; we do not know
either. For the same question without the symmetry, that is, for the smallest number of settings per party
with critical visibility of the Werner state below $1/\sqrt2$, the authors of
\cite{BrierleyNavascuesVertesi2016} conjecture that $24$ is the correct number or is very close to it.

\section{How the computer-assisted statements are proved}\label{sec:verification}

The facet lists, their completeness, the quantum bounds and Proposition~\ref{prop:paley} are each produced by
a \emph{generator} and proved by a \emph{verifier} that shares no code with it and uses only integers and
rationals (or $\mathbb Q(\sqrt d)$), apart from three steps in floating point: for $n\le4$ a further count of the facets, by qhull;
the recognition of the CHSH-type classes, whose value is derived by hand in Section~\ref{sec:quantum}; and, for $n=5$, the counts of
common vertices inside the double-description program, computed as products of $0$--$1$ matrices in single precision, which are
exact here (sums of at most $136$ ones). The $f$-vectors and the other counts are exact computations by a single
program each in the package, except those listed under ``Data and code availability'' as not distributed; separate code,
also not distributed, gave the same numbers.

\paragraph{Facet lists.} For $n\le4$ the generator is a double-description code in exact arithmetic
\cite{cddlib}; for $n=5$ it is an adjacency decomposition \cite{BremnerDutourSchurmann2009}: for one
representative $F$ of each known class, the facets of $F$ (the ridges of $\Pi_5$ in $F$) are computed and $F$
is rotated around each of them, until no new class appears. The verifier receives only the list of
representatives and checks: (A)~each is valid and its tight vertices have affine rank $\dim\Pi_n-1$;
(B)~the classes are distinct and the orbit sizes add up; (C)~every ridge of every representative lies in a
second listed facet. Since the list is invariant under the group, (C) says that it is closed under adjacency,
and the facet graph of a polytope is connected; hence the list is complete.

For $n\le4$, (C) is established by a recursive closure argument on the face lattice that uses no polyhedral
solver, which also yields the $f$-vectors. For $n=5$ the ridges of each representative are computed by an exact
double-description program written for the verifier (integer and rational arithmetic except for the counts named above,
independent of \cite{cddlib}), whose
output is itself checked against all vertices; for $450$ of the $463$ classes (those with at most $28$ vertices)
the closure argument was run as well (that run was interrupted by a time limit after these $450$ classes,
with no failure, and its results were taken from its log). The numbers of ridges obtained by the three programs agree wherever they
were run. \emph{For the $13$ largest classes ($29$ to $136$ vertices, $15\,962$ facets, among them the
zero-lifted classes) statement (C) rests on the correctness of the double-description program together with
its agreement with \cite{cddlib}}; it is an exact computation, not a certificate that can be checked without
trusting an enumeration algorithm. Negative tests: at $n=4$ the verifier rejects the list with any single
class removed ($8$ of $8$); at $n=5$, nine tests in which one of five classes was removed and one neighbouring
class was examined were all rejected, which tests the detection of a missing neighbour and not the whole run.

\paragraph{Invariants.} The counts of Sections~\ref{sec:restr}--\ref{sec:vertical} (ranks, stabilizers,
canonical forms under the two symmetry groups) are exact computations by one program each, with no separate
verifier; the orbit count for $C_4$ reproduces the published number of facets, $27\,968$. They were recomputed
from the list of representatives with independent code, with no mismatch on the $463$ classes. The $90$ classes of the facet $D_1=1$ were recomputed from its $136$ vertices by an independent program; the
comparisons of Theorem~\ref{thm:L} with all facets of $\CUT_5$ and $\CUT_6$ come from independent programs written in
three of the AI reviews mentioned at the end of the paper, all of which use \cite{cddlib} for the enumeration.

\paragraph{Paley graphs.} The generator computes $\bC=\max_a\|Wa\|_1$ and a rank modulo a
prime; for $n\le17$ the verifier enumerates all pairs $(a,b)$, computes the rank of the tight vertices over the rationals by
fraction-free elimination, and checks the identities of Lemma~\ref{lem:conf}. For $n=25,29$ the pairs cannot
be enumerated; an independent program enumerated all sign vectors $a$ and computed the rank of the tight
vertices over the rationals, with the same result.

\paragraph{Quantum bounds.} The generator solves a semidefinite program in floating point, finds vectors in
$\R^3$ by alternating optimization, and rounds both to rationals. The verifier checks $\Diag(t)\pm W\succeq0$ by
an exact $LDL^T$ factorization and the norms of the vectors exactly, which gives an enclosure
$[\bC/\sum t,\ \bC/\langle W,E\rangle]$ of $v^*$. For the closed forms the verifier works in
$\mathbb Q(\sqrt d)$ and checks positive semidefiniteness through the signs of all principal minors; three
certificates altered on purpose were rejected. For the $24\times24$ matrix at the end of Section~\ref{sec:quantum}, the generator
builds $W$ and the rational vectors from the supplementary notebook of \cite{BrierleyNavascuesVertesi2016} and
recomputes the published local bound of $M$; the verifier takes $W$ and the vectors, recomputes $\bC(W)$ by
enumeration and checks the inequality exactly.

\paragraph{Timings.} On a laptop (8 cores, 16 GB): generation of the $n=5$ list about one hour; verification
about half an hour by double description (more if other programs are running), plus about two hours for the closure argument on $450$ classes;
certificates and their verification a few minutes.

\section{Open questions}

\begin{enumerate}
\item A description, by families valid for all $n$, of the $455$ classes of $\Pi_5$ that involve all five indices, beyond
the lifts of the pentagonal facets and the pentagon inequality. For which conference graphs is \eqref{eq:paley} a facet of $\Pi_n$
(Paley graphs: yes for $5$, $13$, $17$ points, no for $9$, $25$, $29$)?
\item Closed forms, as in Corollary~\ref{cor:hyp}, for the lifts of the non-hypermetric facets of $\CUT_n$; such facets exist
exactly for $n\ge7$ \cite{DezaLaurent}.
\item The first $n$ with a facet of $\Pi_n$ below $1/\sqrt2$: it lies between $6$ and $20$ without a bound on
the dimension and between $6$ and $24$ for qubits (Section~\ref{sec:quantum}).
\item Closed forms for the remaining quantum values (for instance class $7$ of Table~\ref{tab:four}).
\item The facets of $\Pi_6$.
\end{enumerate}

\section*{Data and code availability}\label{sec:data}

The ancillary package of this paper contains the list of the $463$ representatives of the classes of $\Pi_5$
with their invariants (one row per class), the lists for $n\le4$ and for the liftings, the certificates of the
quantum bounds, the generators, the verifiers and the logs of the main runs, with the commands and the timings. The verifiers
are Python programs (version 3.12) that compute in integers and rationals, apart from the steps named in
Section~\ref{sec:verification}; from the root of the package,

{\small
\begin{verbatim}
python feasibility/p30/verify_adm_p30.py 5 --dd all
python feasibility/p30/verify_adm_p30.py 5 --quantum
python feasibility/p30/verify_adm_p30.py 5 --exact
python feasibility/p30/verify_conference_p30.py 17
\end{verbatim}
}
\noindent check the completeness of the list for $n=5$ (about half an hour), the enclosures of $v^*$ for its classes,
the closed forms of Table~\ref{tab:exact} and the Paley cases up to $n=17$; the remaining commands and the versions of the
libraries are in the README of the package. Not included are the programs that the reviews wrote for the
comparison with \cite{DezaDutour2016}, for the number $11$ of Section~\ref{sec:lifting}, for the numbers $228$ and $154$ of
Section~\ref{sec:corr}, for the orbit of $D5_1$, for the identification of classes $5$ and $6$ of $\Pi_4$ with the inequalities
of \cite{Gisin2009}, for the number $55$ of Section~\ref{sec:vertical}, for Theorem~\ref{thm:L} on all
facets of $\CUT_5$ and $\CUT_6$ and on the clique-web facet, for the values of the $20\times20$ matrix and the symmetry
of the $97\times97$ matrix, for the second computation of the Paley cases $n=25$ and $29$, for the search in $\R^3$ on the facet
of $\Pi_6$, for the altered certificates of Section~\ref{sec:verification} and for the recomputation of the counts.

\section*{Statements and declarations}

\paragraph{Funding and competing interests.} The author received no specific funding for this work and
declares no relevant financial or non-financial competing interests.

\paragraph{Author contribution.} Maurizio Falconi is the sole author.

\paragraph{Use of artificial intelligence.} The author directed the research. Anthropic Claude, used through
Claude Code, was the tool for exploring the problem, developing the statements and their proofs, writing the
programs, running the computations and drafting the text. Further instances of it reviewed the paper and the
ancillary files, looking for errors, and the corrections that followed are included here. The tool is not an author. The
computational claims rest on the programs described in Section~\ref{sec:verification}, and any reader can run the
verifiers again. The author read the proofs, oversaw the checks and takes responsibility for the research, text,
proofs and code.

\end{document}